\documentclass[aps,prx,reprint,superscriptaddress,floatfix,raggedbottom]{revtex4-2}
\usepackage{graphicx}
\usepackage{amsmath}
\usepackage{amssymb}

\graphicspath{./}

\begin{document}

\title{Orbital Character Encoded in the Complementary Photoemission Intensities from Silicon Conduction and Valence Bands}

\author{N.~R.~S.~van Venrooij}
\affiliation{Department of Physics and Astronomy, University of Iowa, Iowa City, IA 52242, USA}
\affiliation{London Centre for Nanotechnology, University College London, London WC1H 0AH, UK}

\author{Procopios Constantinou}
\affiliation{London Centre for Nanotechnology, University College London, London WC1H 0AH, UK}
\affiliation{Swiss Light Source, Paul Scherrer Institute, CH-5232 Villigen-PSI, Switzerland}

\author{Taylor J.~Z.~Stock}
\affiliation{London Centre for Nanotechnology, University College London, London WC1H 0AH, UK}
\affiliation{Department of Electronic and Electrical Engineering, University College London, London WC1E 6BT, UK}

\author{Neil J.~Curson}
\affiliation{London Centre for Nanotechnology, University College London, London WC1H 0AH, UK}
\affiliation{Department of Electronic and Electrical Engineering, University College London, London WC1E 6BT, UK}

\author{Vladimir N.~Strocov}
\affiliation{Swiss Light Source, Paul Scherrer Institute, CH-5232 Villigen-PSI, Switzerland}

\author{Gabriel Aeppli}
\affiliation{Swiss Light Source, Paul Scherrer Institute, CH-5232 Villigen-PSI, Switzerland}
\affiliation{Institute of Physics, \'Ecole Polytechnique F\'ed\'erale de Lausanne (EPFL), 1015 Lausanne, Switzerland}
\affiliation{Department of Physics, ETH Z\"urich, 8093 Z\"urich, Switzerland}

\author{Michael E.~Flatt\'e}
\email{michaelflatte@quantumsci.net}
\affiliation{Department of Physics and Astronomy, University of Iowa, Iowa City, IA 52242, USA}
\affiliation{Department of Applied Physics and Science Education, Eindhoven University of Technology, Eindhoven 5612 AZ, The Netherlands}

\author{Steven R.~Schofield}
\email{s.schofield@ucl.ac.uk}
\affiliation{London Centre for Nanotechnology, University College London, London WC1H 0AH, UK}
\affiliation{Department of Physics and Astronomy, University College London, London WC1E 6BT, UK}

\begin{abstract}
Photoemission spectra encode systematic, zone-dependent intensity modulations that reflect both the orbital structure of electronic states and the multi-atom crystal basis, yet their full phenomenology in cubic, covalent semiconductors, like silicon, remains unexplored. Here, using soft X-ray angle-resolved photoemission spectroscopy (SX-ARPES) of $\delta$-doped silicon, we report the first experimental observation and theoretical identification of complementary zone-dependent extinction between band-edge states of distinct orbital symmetry in silicon, extending across the full three-dimensional momentum space. Our measurements further reveal a systematic decay of the intensity with increasing $k_\perp$ over many Brillouin zones, and intra-zone intensity modulations. A microscopic tight-binding photoemission model with an envelope-function treatment of the two-dimensional electron gas (2DEG) quantitatively accounts for the extinction patterns and qualitatively for the intensity decay. The model establishes that the extinction reflects both the multi-atom crystal basis and band-edge orbital symmetry, that the intensity decay along $k_\perp$ may be linked to the atomic form factor, and that intra-zone modulations arise from momentum-dependent orbital phases. The experimental and theoretical framework established here provides a foundation for reading orbital-symmetry and phase information from photoemission intensities in silicon, a framework for interpreting the photoemission intensities of $\delta$-layer states, and direct guidance for characterizing deeply buried $\delta$-layers by future hard X-ray ARPES. It also points toward routes for extracting orbital-transport (orbitronics) parameters and the quantum metric tensor of silicon's band-edge states from future polarization-resolved measurements.
\end{abstract}

\maketitle

\section{Introduction}\label{sec:intro}
The atomic-scale control of dopant impurities in semiconductors provides enormous opportunities for the development of large-scale reliable quantum information technologies. The electronic and magnetic states of individual dopants provide, arguably, the ideal physical basis for solid-state qubits~\cite{koenraad2011,Schofield2025}. Realizing such devices requires not only the deterministic placement of large arrays of single dopants, but also the fabrication of nanoscale one- and two-dimensional assemblies of lines and clusters of dopants that can serve as quantum dots, control gates, interconnects, and electrical contacts. It is critical therefore that we develop the experimental and theoretical frameworks needed to characterize these systems in detail, across their diverse structural and electronic configurations.

Angle-resolved photoemission spectroscopy (ARPES) provides an indispensable, non-destructive means to directly probe the effective masses, Fermi surfaces, and band dispersions of crystalline materials and nanostructured surfaces and interfaces~\cite{Lu2012}. Soft X-ray (SX) ARPES employs higher photon energies than traditional vacuum ultraviolet (VUV) ARPES, yielding larger photoelectron kinetic energies that enable direct investigation of electronic states several nanometers beneath the surface~\cite{Strocov2019}. Simultaneously, SX-ARPES extends the accessible region of reciprocal space, such that these dispersions can be mapped across multiple Brillouin zones both parallel and perpendicular to the surface; the latter is inaccessible in VUV-ARPES, where the shorter inelastic mean free path at lower kinetic energies produces sufficient broadening to wash out the out-of-plane momentum resolution.

In principle, we might expect any feature appearing within a Brillouin zone to repeat throughout reciprocal space in a periodic fashion, as required by the crystal's translational symmetry. In practice, however, the amplitude of that feature also depends on the Fourier component of the strictly periodic Bloch functions associated with the initial electronic state. Such amplitude modulations, termed ``structure factors'', arise from two intertwined contributions: the geometric arrangement of atoms within the Wigner-Seitz cell, producing interference between photoelectrons from multiple atomic sites in analogy with the X-ray crystallographic structure factor, and the orbital symmetry and spatial form of the electronic wavefunctions at each site, a dependence absent from X-ray crystallography, where atomic form factors reflect only electron density. Photoemission structure factors therefore constitute a sensitive \emph{in situ} probe of the atomic wavefunctions of the crystal constituents as modified by the bonding environment, encoding both crystal geometry and orbital character. Such photoemission structure-factor effects have previously been reported in two-dimensional or surface-projected systems: graphite~\cite{Shirley1995,Daimon1995,Daimon2006,Matsui2018}, surface-sensitive photoemission from the wide-gap ionic crystal LiF(100)~\cite{Shirley1996}, and an Ag-terminated Si(111) surface~\cite{Hirahara2004}. These studies established that zone-dependent intensity patterns arise from the multi-atom basis geometry. In graphite, a structure-factor-driven alternating extinction of photoemission intensity between bonding and antibonding $\pi$ bands has been reported along the interlayer direction~\cite{Matsui2018}. While this establishes an orbital symmetry contribution to the photoemission structure factor, the symmetry is an intrinsic property of the $\pi$ band, not a distinction between fundamentally different electronic states. Such complementary extinction has not previously been observed between distinct bands, such as the valence and conduction band edges of a semiconductor, nor has it been seen across three-dimensional momentum space. A quantitative framework connecting the modulations to the full multi-orbital atomic structure, required to compare with modern theories of electronic structure, has likewise not been established for a covalent cubic semiconductor.

Here, we report the first experimental observation of photoemission structure-factor effects in a covalent cubic semiconductor, and their explicit identification via a microscopic theory of the photoemission intensity. Our experiments comprise multi-Brillouin-zone SX-ARPES measurements of bulk and nanostructured silicon containing atomically thin $\delta$-doped layers~\cite{Matmon2018,Sullivan2004,Shamim2014,Miwa2013,Mazzola2018,Holt2020,Miwa2014,Constantinou2023}. As a photon-in/electron-out technique, ARPES ordinarily provides access only to the valence bands of semiconductors; however, the high doping densities in our $\delta$-layers~\cite{Stock2020,Constantinou2023} produce a heavily occupied two-dimensional electron gas (2DEG), enabling direct access to two-dimensional conduction-band states alongside the bulk-like valence bands. This provides simultaneous experimental access to both band edges within the same material, offering an unprecedented vantage point for comparing structure-factor effects between states of fundamentally distinct character at the two band edges. In measurements of energy-momentum dispersions and constant-energy momentum maps across multiple Brillouin zones, in both in-plane and out-of-plane momentum directions, we observe that valence-band and conduction-band states exhibit pronounced, zone-dependent intensity modulations: emission from each is largely extinguished in alternating Brillouin zones. Strikingly, these modulations are complementary, with valence-band emission suppressed in precisely those zones where conduction-band intensity is strong, and vice versa.

To establish the origin of these effects, we develop a microscopic model of the photoemission intensity that integrates a tight-binding description of the silicon lattice with an envelope-function representation of the 2DEG states, without the need to construct explicit supercells, offering a simplified and accessible framework for future studies. Previous theoretical treatment for graphite~\cite{Daimon1995} assumed a one-orbital basis that allows the structure factor to be factored out from all other contributions to the photoemission intensity; this is fundamentally not possible in silicon, where the intensity depends strongly on momentum-dependent linear combinations of the different atomic basis states comprising the electronic wave functions. The framework quantitatively reproduces the observed Brillouin-zone extinction, confirming that photoemission structure-factor effects are responsible. Crucially, it establishes that the complementary extinction of valence- and conduction-band states reflects the bonding and antibonding character of the two band edges acting through the three-dimensional diamond two-atom basis: the first identification of complementary extinction between band-edge states of distinct orbital symmetry, unified with the zone-selection effect across the full three-dimensional momentum space. Beyond this extinction, the model additionally accounts qualitatively for finer features of the intensity modulations: a decay of photoemission intensity with increasing Brillouin-zone index that we link to the atomic form factor, and intra-zone intensity variations arising from momentum-dependent orbital phases.

These insights provide a foundation for reading orbital-symmetry and phase information from photoemission intensities in silicon, a framework for interpreting the photoemission intensities of $\delta$-layer states, and direct guidance for characterizing deeply buried $\delta$-layers by future hard X-ray ARPES.

\section{Experimental Methods}\label{sec:exp}

Silicon (001) samples (n-type, 10 $\Omega$ cm) were prepared in ultrahigh vacuum ($<2\times10^{-10}$ mbar) by degassing at 550 $^\circ$C overnight, followed by flash annealing to 1200 $^\circ$C to remove residual surface oxygen and carbon. For $\delta$-layer fabrication, atomically clean surfaces were exposed to a self-terminating saturation dose of arsine (AsH$_3$) and subsequently annealed at 350 $^\circ$C for 2 min to substitutionally incorporate arsenic into the top surface layer~\cite{Stock2025}. For bulk silicon reference samples, the arsine dosing step was omitted. The substrates were then encapsulated by overgrowing 2 nm of epitaxial silicon at a deposition rate of one monolayer per minute. To maximize dopant confinement~\cite{Stock2020,Keizer2015}, the substrate temperature was controlled in three stages: deposition of the first 1.3 nm at room temperature, a brief anneal at 500 $^\circ$C for 15 s, and subsequent low-temperature epitaxial growth at 250 $^\circ$C for the remainder of the film.

The samples were removed from vacuum and transported under clean ambient conditions to the ADRESS beamline at the Swiss Light Source \cite{Strocov2014,Strocov2010}. SX-ARPES measurements were performed at a base temperature of 12 K to maximize the coherent spectral fraction, which is otherwise reduced by thermal atomic motion \cite{Braun2013}. The accessible photon-energy range was $h\nu=350$--$1500$ eV, with a photon flux of up to $10^{13}$ photons s$^{-1}$. Circularly polarized light was used for all data in the main text to suppress polarization-dependent variations in the photoemission matrix elements; the polarization dependence is characterized separately in the Supplemental Material~\cite{SM}. The photoelectron momentum component $k_x$ was measured directly via the emission angle along the analyzer slit, while $k_y$ was varied by sample tilt and $k_z$ by tuning the photon energy $h\nu$. The combined beamline and analyzer energy resolution ranged from 50 meV at $h\nu=400$ eV to 90 meV at $h\nu=700$ eV, and the angular resolution of the PHOIBOS-150 analyzer was $0.1^\circ$. The measured intensities were background subtracted, without further normalization. Further details of the experimental geometry and SX-ARPES setup can be found in Ref.~\citenum{Strocov2014}.

\section{Theoretical Model}\label{sec:theory}

We use a theoretical framework for the photoemission intensity in bulk silicon that combines a structure-factor formalism \cite{Daimon1995} with an envelope-function description for modeling the 2D confined conduction band states  \cite{Constantinou2023,Strocov2018}. The model is directly built including the multi-site and multi-orbital character of the bulk silicon electronic wave functions in both conduction and valence bands,  and we extend this to also explicitly capture the influence of quantum confinement in the 2DEG on the conduction-band photoemission intensity.

Within the electric dipole approximation the photoemission intensity can be written using Fermi's golden rule as
\begin{equation}
    \label{FGR}
    I(\mathbf{q}, \omega) = \frac{2\pi}{\hbar} \left| \langle f | \epsilon \cdot \hat{\mathbf{p}} | i \rangle \right|^2 \times \rho(\mathbf{k}, \omega),
\end{equation}
where $|i\rangle$ and $|f\rangle$ are the initial and final states, respectively, $\epsilon$ is the polarization vector, $\hat{\mathbf{p}}$ is the momentum operator, $\omega$ is the binding energy, and $\rho(\mathbf{k}, \omega)$ is the single-particle spectral function. Here $\mathbf{k}$ denotes the crystal momentum of the initial Bloch state whereas $\mathbf{q}$ is the momentum of the photoelectron in the final state. The wavefunction $ \psi_{i}(\mathbf{r}) = \langle \mathbf{r}|i\rangle $ of the initial state is obtained within a tight-binding description and is written as

\begin{equation}
\label{eq:psi_bulk_compact}
\psi_i^{\mathrm{(bulk)}}(\mathbf{r}) \;=\;
\sum_{\mathbf{R}}
\sum_{\alpha,\mu}
a_{\alpha\mu}\,e^{\mathrm{i}\,\mathbf{k}\cdot\big(\mathbf{R}+\boldsymbol{\tau}_\alpha\big)}\;
\phi_{\alpha\mu}\!\left(\mathbf{r}-\mathbf{R}-\boldsymbol{\tau}_\alpha\right).
\end{equation}
Here $a_{\alpha\mu}$ are the linear-combination-of-atomic-orbitals (LCAO) coefficients for the $\mu$-th orbital of the $\alpha$-th atom within a unit cell,
$\mathbf{R}$ are the Bravais lattice translation vectors, $\boldsymbol{\tau}_{\alpha}$ are the components of the basis vector locating atom $\alpha$ within the corresponding Bravais lattice unit cell, the exponential factor $e^{\mathrm{i}\mathbf{k}\cdot(\mathbf{R}+\boldsymbol{\tau}_\alpha)}$ enforces Bloch periodicity and assigns the correct crystal momentum to each atomic orbital, and $\phi_{\alpha\mu}(\mathbf{r})$ is the atomic orbital of type $\mu$ on atom $\alpha$. Note that we denote $\mathrm{i}=(-1)^{1/2}$ to distinguish i from the label $i$ used for the initial electronic state. The wave function of the final state is represented by a plane wave $\psi_f(\mathbf{r})=\langle \mathbf{r}|f\rangle = e^{\mathrm{i}\mathbf{q}\cdot\mathbf{r}}$, without inelastic mean free path (IMFP) damping of $q_\perp$; the omitted IMFP damping would introduce only a broadening in $k_\perp$ that does not affect the structure-factor modulations we report here~\cite{strocov_intrinsic_2003}. IMFP effects on peak widths have been treated explicitly in our earlier work~\cite{Constantinou2023}. The momentum matrix element can now be recognized as a Fourier transform of the initial bulk state; its magnitude yields the photoemission intensity of the bulk silicon states
\cite{Daimon1995}
\begin{equation}
    I(\mathbf{q},\omega) \propto |\epsilon \cdot \mathbf{q}|^2 \Big|\sum_{\alpha,\mu}
    a_{\alpha \mu} \sum_{\mathbf{G}} \delta_{\mathbf{q-k,G}}e^{-\mathrm{i}\boldsymbol{\tau}_\alpha \cdot (\mathbf{q-k})}\tilde{\phi}_{\alpha \mu}(\mathbf{q})\Big|^2,
    \label{PI_bulk}
\end{equation}
where the sum over $\mathbf{G}$ runs over reciprocal lattice vectors. $\tilde{\phi}_{\alpha \mu}(\mathbf{q})$ denotes the Fourier transform of the atomic orbital evaluated at $\mathbf{q} = \mathbf{G+k}$ and the dipole matrix element reduces to the factor $|\epsilon \cdot \mathbf{q}|^2$ for a plane-wave final state.

The $\delta$-doping plane creates a 2DEG of order 100~meV below the conduction band, inducing one or more bound states in the out-of-plane direction with the character of the lowest conduction-band state of the bulk tight-binding model. To account for the out-of-plane behavior, we incorporate an out-of-plane envelope function modulating this band. With the introduction of a 2DEG equation~(\ref{eq:psi_bulk_compact}) becomes
\begin{widetext}
\begin{equation}
\label{eq:psi_i}
\psi_i(\mathbf{r}) =
\sum_{\mathbf{R}_\parallel,R_\perp}
\sum_{\alpha,\mu}
a_{\alpha\mu}\,
e^{\mathrm{i}\,\mathbf{k}_\parallel\cdot\left(\mathbf{R}_\parallel+\boldsymbol{\tau}_{\alpha\parallel}\right)}
2\cos\!\big[k_0(R_\perp+\tau_{\alpha\perp})\big]\,
F(r_\perp)\,
\phi_{\alpha\mu}\!\left(
\mathbf{r}_\parallel
-\mathbf{R}_\parallel-\boldsymbol{\tau}_{\alpha\parallel},  r_\perp
-R_\perp-\tau_{\alpha\perp}
\right),
\end{equation}
\end{widetext}
\noindent where the sums over $\mathbf{R}_\parallel$ and $R_\perp$ run over the set of Bravais lattice vectors parallel and perpendicular to the $\delta$-layer, respectively,
$\boldsymbol{\tau}_{\alpha\parallel}$ and $\tau_{\alpha\perp}$ are the corresponding components of the basis vector locating atom $\alpha$ within the unit cell, and
$F(r_\perp)$ is the envelope function that modulates the conduction-band states in the $\delta$-layer. The cosine term arises from interference between the forward- and backward-propagating components $e^{\pm \mathrm{i}k_0(R_\perp+\tau_{\alpha\perp})}$, producing a standing-wave character normal to the $\delta$-layer, where $k_0$ is the fixed out-of-plane crystal momentum at the conduction-band minimum.
The photoemission intensity for an initial 2DEG confined state may be written as
\begin{widetext}
\begin{equation}
    I_\text{2DEG}(\mathbf{q},\omega) \propto |\epsilon \cdot \mathbf{q}|^2 \Big| \sum_{\alpha, \mu} \sum_{\mathbf{G}} \delta_{\mathbf{G}_\parallel, \mathbf{q}_\parallel - \mathbf{k}_\parallel}\, e^{-\mathrm{i} \boldsymbol{\tau}_{\alpha} \cdot \mathbf{G}} \sum_{\sigma = \pm 1} a_{\alpha \mu}(\mathbf{k}_\parallel,\sigma k_0)\,\tilde{F}(q_{\perp} - \sigma k_0 - G_{\perp})\,\tilde{\phi}_{\alpha\mu}(\mathbf{q}) \Big|^2,
    \label{PI_delta}
\end{equation}
\end{widetext}
\noindent where $\mathbf G=(\mathbf G_\parallel,G_\perp)$ runs over the three-dimensional reciprocal lattice, $\tilde{F}$ and $\tilde{\phi}_{\alpha\mu}$ are, respectively, the Fourier transforms of the envelope and atomic wavefunctions, and $\sigma = \pm 1$ labels the two traveling-wave components of the standing-wave 2DEG state at out-of-plane crystal momenta $\pm k_0$. The LCAO coefficients of the two traveling-wave components are those of the bulk Bloch states at $(\mathbf{k}_\parallel,\pm k_0)$, related by time reversal, $a_{\alpha\mu}(-k_0)=a^*_{\alpha\mu}(k_0)$; Eq.~(\ref{eq:psi_i}) is written for real coefficients, and the general case enters Eq.~(\ref{PI_delta}) through $a_{\alpha\mu}(\mathbf{k}_\parallel,\sigma k_0)$. A more detailed derivation of this expression is shown in the Supplemental Material.

The ground-state envelope is described by finite square-well wave functions (Supplemental Material~\cite{SM}), enabling analytic Fourier transforms; the atomic orbital Fourier transforms are evaluated by expanding the plane-wave final state in spherical harmonics and exploiting their orthogonality~\cite{Daimon1995}, using hydrogenic radial functions with orbital-specific effective nuclear charges ($Z_{3s}=4.90$ and $Z_{3p}=4.29$~\cite{Clementi1963}, and $Z_{s^*}=8.7$, with the $s^*$ orbital represented by a 4s function) and signs following the Slater--Koster convention of Ref.~\cite{VOGL1983}. More accurate Airy-function solutions for a triangular confinement potential would primarily increase the $k$-space broadening of the simulated conduction-band states without affecting the underlying physical interpretation. Intensities are summed incoherently over bands, photoelectron spin, in-plane reciprocal-lattice vectors, and the $\pm k_0$ valleys (a coherent sum gives identical results), and coherently over $G_\perp$ for each state; energies are Gaussian-broadened for comparison with experiment.

We implement the tight-binding model by Vogl~\cite{VOGL1983}, which adds an additional $s^*$-orbital to the standard $sp^3$-basis. For the valence band we use the optimized tight-binding parameters~\cite{Klimeck2000} by Klimeck et al.  whereas for the conduction band we use Vogl's own fitting parameters. This is the simplest model that predicts an indirect band gap for silicon. The model, however, produces conduction band minima at $\mathbf{k}=(0,0,0.74)(2\pi/a)$ (and cubic permutations) rather than the accepted $\mathbf{k}=(0,0,0.85)(2\pi/a)$. A more complex tight-binding model with $d$ orbitals may produce more accurate results for the valley locations but would not otherwise change the  induced interference patterns studied here.

The $\delta$-layer breaks the translational periodicity of the bulk crystal in the out-of-plane direction, so that the confined electronic states are $k_\perp$-dispersionless. It therefore suffices to evaluate a bulk tight-binding model for a fixed value of $k_0$ while varying $k_\parallel$. In addition to that, by inspecting equations (\ref{PI_bulk}) and  (\ref{PI_delta}) we see that the atomic wavefunction in reciprocal space is centered around $\mathbf{q} = 0$, this  translates to a decaying ARPES-intensity pattern.

We note that at the photon energies relevant to SX-ARPES, core-orthogonalization contributions to the photoemission matrix element can become significant, since the increasingly rapid oscillation of the final-state wave at higher photon energy progressively shifts matrix-element sensitivity from the delocalized valence orbital toward the ion-core region, consistent with the general decay of atomic photoionization cross sections with photon energy~\cite{YehLindau1985}; we do not include such corrections here, however, since our aim is a simple model that isolates the interference mechanisms underlying the observed intensity modulations. Such corrections affect the overall matrix-element magnitude, not the relative sublattice phases that govern this interference.

\section{Results}\label{sec:results}

\begin{figure}[t]
\centerline{\includegraphics[width=0.9\columnwidth]{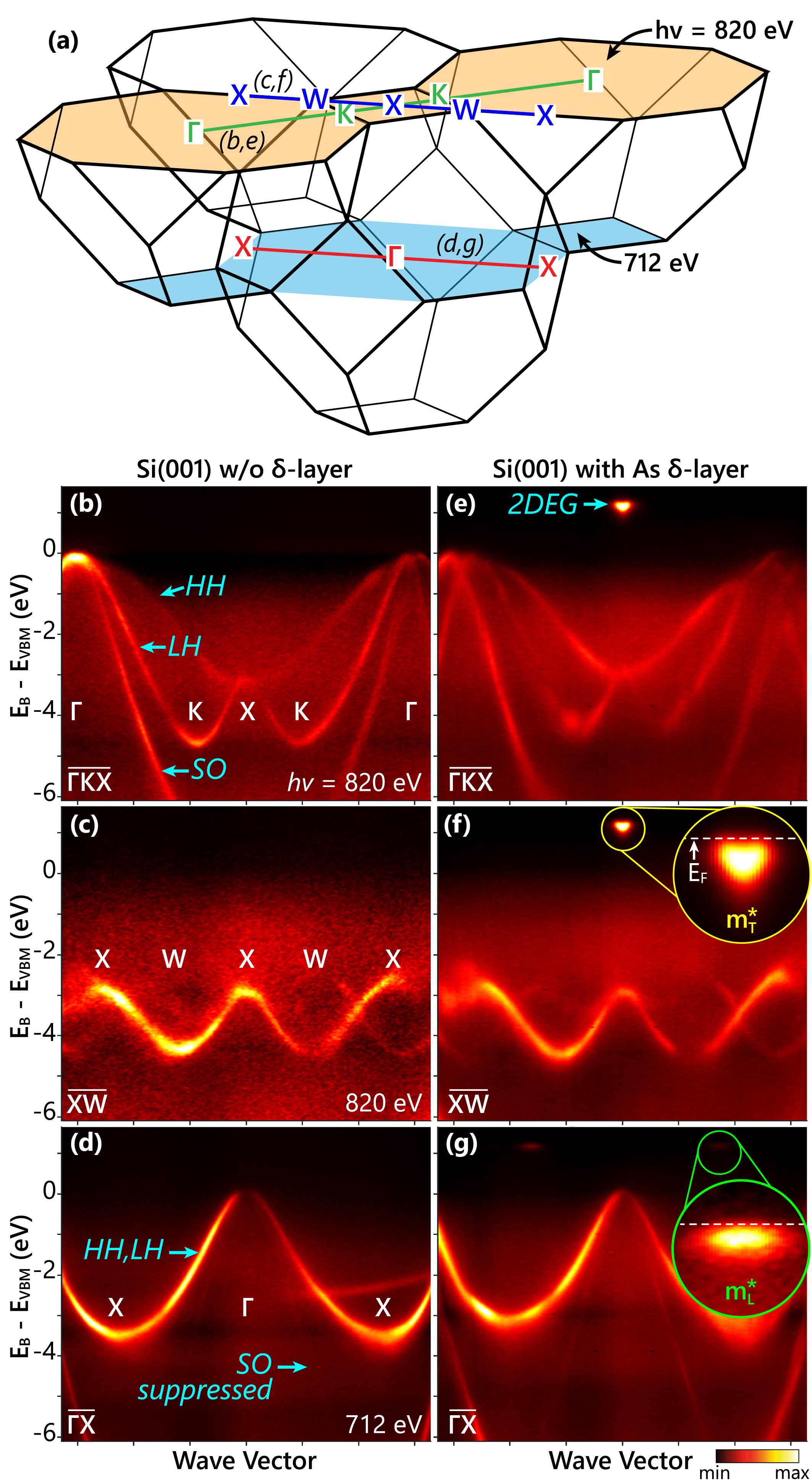}}
\caption{SX-ARPES measurements of the silicon energy--momentum dispersion.
(a) Schematic of the silicon Brillouin zone in a repeated-zone representation, with the three measurement directions indicated.
Data were acquired at photon energies of 712 and 820~eV; for the $\bar{\Gamma}\text{--}\bar{\mathrm{K}}\text{--}\bar{\mathrm{X}}$ and $\bar{\mathrm{X}}\text{--}\bar{\mathrm{W}}$ cuts, the experimental plane was offset slightly lower in $k_\perp$ to intersect the conduction-band minimum at $0.85(\bar{\Gamma}\text{--}\bar{\mathrm{X}})$.
Panels (b--d): bulk silicon; (e--g): arsenic $\delta$-layer sample.
The heavy-hole (HH), light-hole (LH), and split-off (SO) valence bands appear in both samples; an additional 2DEG subband emerges at the conduction-band minimum in the $\delta$-layer sample.
The SO band, visible at 820~eV [(b,e)], is suppressed in the $\bar{\Gamma}\text{--}\bar{\mathrm{X}}$ direction at 712~eV [(d,g)].
Energies are relative to the valence-band maximum. Insets in (f,g) show magnified views of the 2DEG; the dashed line marks $E_\mathrm{F}$ and $m^*_\mathrm{T}$, $m^*_\mathrm{L}$ denote the transverse and longitudinal effective masses.\label{Fig1}}
\end{figure}

Figure~\ref{Fig1} presents soft X-ray angle-resolved photoemission spectroscopy (SX-ARPES) measurements of the energy--momentum dispersion of silicon along the principal high-symmetry directions
$\bar{\Gamma}\text{--}\bar{\mathrm{K}}\text{--}\bar{\mathrm{X}}$,
$\bar{\mathrm{X}}\text{--}\bar{\mathrm{W}}$, and
$\bar{\Gamma}\text{--}\bar{\mathrm{X}}$. These high-symmetry directions are shown schematically in Fig.~\ref{Fig1}a.
All measurements were acquired in the plane of the silicon surface at fixed values of the out-of-plane momentum $k_\perp$ (perpendicular to the surface), with in-plane momentum $k_\parallel$ (parallel to the surface) recorded simultaneously across the finite angular acceptance range of the photoelectron analyzer ($\pm 10^\circ$); $k_\perp$ was selected by tuning the photon energy.
Data along $\bar{\Gamma}\text{--}\bar{\mathrm{X}}$ passing through the zone center (Fig.~\ref{Fig1}d,g) were obtained using a photon energy of 712~eV
($k_\perp = 13.9~\text{\AA}^{-1}$).
For the $\bar{\Gamma}\text{--}\bar{\mathrm{K}}\text{--}\bar{\mathrm{X}}$ and
$\bar{\mathrm{X}}\text{--}\bar{\mathrm{W}}$ cuts (Fig.~\ref{Fig1}b,c,e,f), a photon energy of 820~eV
($k_\perp = 14.8~\text{\AA}^{-1}$) was used, corresponding to alignment with the conduction-band minimum along $k_\perp$.

The data compare bulk silicon (Fig.~\ref{Fig1}b--d) with a sample containing an approximately \( 0.5\)~nm thick arsenic \(\delta\)-doped layer buried 2~nm beneath the surface~\cite{Constantinou2023} (Fig.~\ref{Fig1}e--g).
The silicon heavy-hole (HH), light-hole (LH), and split-off (SO) valence bands are observed in both samples.
The \(\delta\)-layer sample exhibits an additional band near the Fermi level close to the \(\bar{\mathrm{X}}\) point.
This band, labeled 2DEG in Fig.~\ref{Fig1}e, corresponds to an occupied 2DEG subband associated with the \(\delta\)-layer at the silicon conduction-band minimum~\cite{Constantinou2023,Miwa2014,Miwa2013,Mazzola2018b}.
It is most clearly observed in Figs.~\ref{Fig1}e,f, where the out-of-plane momentum is tuned to intersect the centroid of the \(+k_0\) conduction-band valley near \(\bar{\mathrm{X}}\).
Along the in-plane \(\bar{\Gamma}\text{--}\bar{\mathrm{X}}\) direction (Fig.~\ref{Fig1}g), the 2DEG  likewise appears on either side of the cut near the two \(\bar{\mathrm{X}}\) points, albeit with reduced overall intensity, consistent with previous reports~\cite{Constantinou2023}.

\begin{figure}[t]
\centerline{\includegraphics[width=0.9\columnwidth]{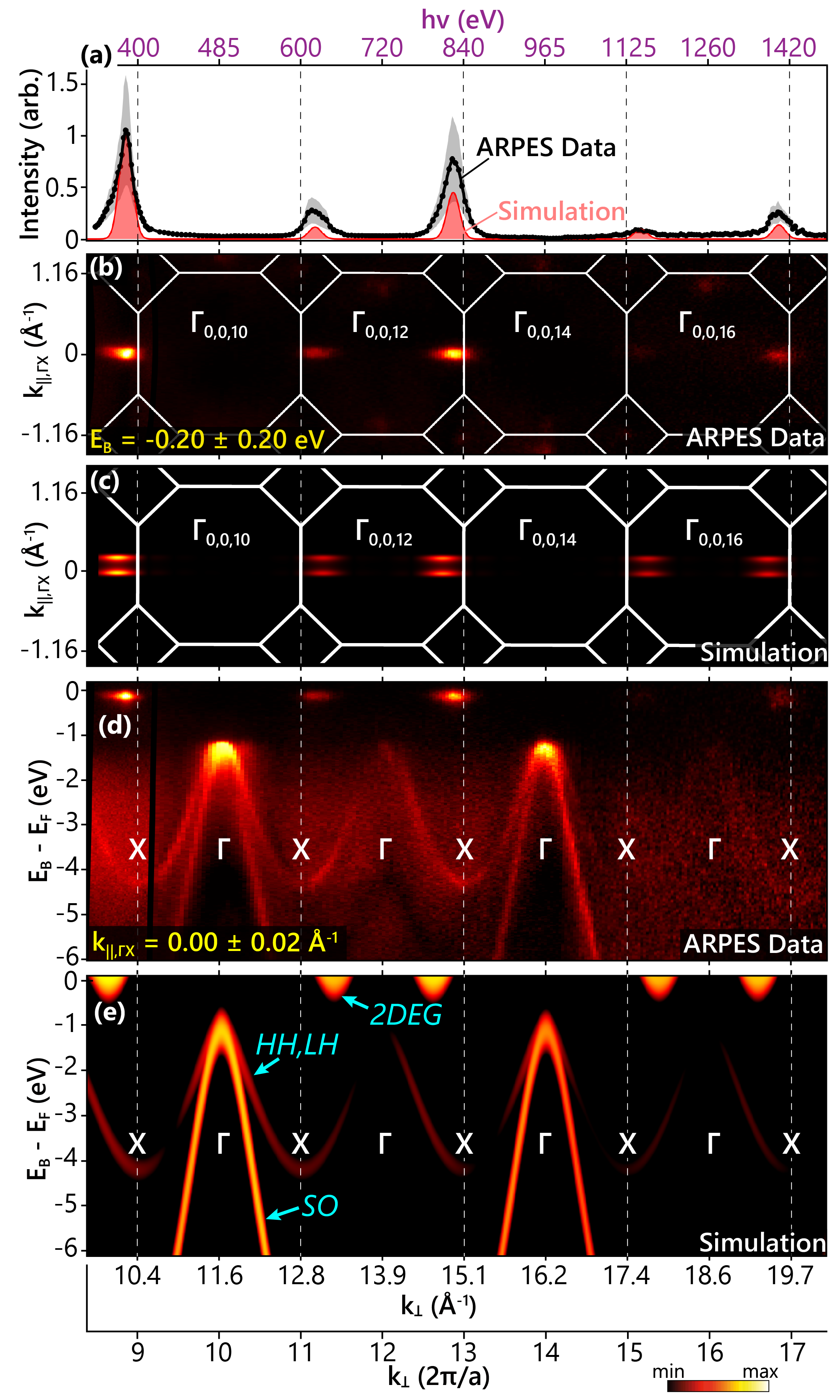}}
\caption{SX-ARPES measurements and theoretical calculations for the $\delta$-layer sample over an extended $k_\perp$ range.
(a) Experimental and simulated 2DEG intensity as a function of $k_\perp$, spanning zones $\Gamma_{0,0,8}$ to $\Gamma_{0,0,16}$, both normalized to unity at the peak at 380~eV, with the simulation rescaled along $k_\perp$ to overlap the experimental peaks (the tight-binding model places the conduction-band pockets slightly inward); the shaded band shows the uncertainty of the measured data.
(b,c) Experimental and theoretical iso-energetic maps at the Fermi level ($E_B - E_\mathrm{F} = -0.20 \pm 0.20$~eV); simulated intensities in (c) are Gaussian-broadened in $k_\parallel$.
(d,e) Experimental and theoretical band dispersion of the 2DEG and VB along $k_\perp$: zones of strong 2DEG intensity coincide with weak VB intensity, and vice versa.
Zones are labeled $\Gamma_{h,k,l}$ with Miller indices $h,k,l$; along $k_\perp$, $l$ increases in steps of 2. $E_B - E_\mathrm{F}$ is the energy relative to the Fermi level (negative below) and $k_{\parallel,\Gamma X}$ the in-plane momentum along $\bar{\Gamma}\text{--}\bar{X}$.
The photon energies at the centroid of the $+k_0$ valley are 380, 820, and 1400~eV; for the $-k_0$ valley, 620 and 1145~eV.\label{Fig2}}
\end{figure}

To investigate photoemission structure factor effects, we acquired SX-ARPES measurements across a broad range of out-of-plane momentum, $k_\perp$, by varying the photon energy of the incident X-rays over the full range accessible in our instrument (350 to 1500~eV) corresponding to nearly five Brillouin zones, from the top of zone~$h,k,l=(0,0,8)$ through to the bottom of zone~$(0,0,18)$ (Figure~\ref{Fig2}).
Figure~\ref{Fig2}d shows the band dispersion along $\bar{\Gamma}\text{--}\bar{\text{X}}$, similar to Figure~\ref{Fig1}g, but now measured along the $k_\perp$ axis normal to the surface and $\delta$-layer planes. As in Figure~\ref{Fig1}g, the data show the valence bands reaching maxima at the $\Gamma$ point and the 2DEG-band pockets near the $\bar{\text{X}}$ points in their respective zone. However, the broad momentum range of the measurement now highlights a strong modulation of the intensity of both the valence bands and the 2DEG subbands in neighboring Brillouin zones.

Figure~\ref{Fig2}b presents an iso-energetic Fermi-surface map over the same $k_\perp$ range, showing photoemission intensity arising solely from the 2DEG. Figure~\ref{Fig2}a shows a line profile of this intensity taken along $k_\perp$ across the Fermi surface in Fig.~\ref{Fig2}b, along with the calculation described further below. The $+k_0$ 2DEG valley of zone~$(0,0,8)$, immediately to the left of the labeled zone~$(0,0,10)$, is visible in Figs.~\ref{Fig2}a,b,d; the $-k_0$ valley of this zone lies outside the measurement range. In the neighboring zone~$(0,0,10)$, however, the expected $\pm k_0$ 2DEG subband pockets are absent. In zone~$(0,0,12)$, both $\pm k_0$ 2DEG subband pockets appear near the $\bar{\mathrm{X}}$ points at the left and right edges of the zone. This behavior repeats periodically, with 2DEG subband pockets visible in zones~$(0,0,8)$, $(0,0,12)$, and $(0,0,16)$, but suppressed in zones~$(0,0,10)$ and $(0,0,14)$.
This behavior is inverted for the valence bands: the dispersion plot in Fig.~\ref{Fig2}d shows that intense valence-band features appear in zones~$(0,0,10)$ and~$(0,0,14)$, while they are strongly attenuated in the neighboring zones, reflecting a reversal of the photoemission structure-factor modulation relative to the 2DEG states.

We show the calculated 2DEG intensity profile, Fermi surface, and band dispersion in Figs.~\ref{Fig2}a, c, and e, respectively, plotted over the same $k$-space range and energy window as the experimental data in Figs.~\ref{Fig2}a, b, and d, enabling direct comparison. The iso-energy Fermi surface contour in Fig.~\ref{Fig2}c is taken at 0.2~eV above the calculated conduction-band minimum, matching the observed binding energy of the 2DEG states in our samples (0.15--0.2~eV below the Fermi level~\cite{Constantinou2023}); this value also ensures that the two lines at $k_\parallel = \pm k_\mathrm{F}$ are sufficiently separated to be individually resolved. Although both lines are clearly resolved in the calculation, they are not individually resolved in the experimental Fermi surface shown in Fig.~\ref{Fig2}b due to finite momentum resolution; however, we have previously published higher-resolution measurements of these states in which both lines are individually resolved and subjected to detailed lineshape analysis~\cite{Constantinou2023}. The corresponding theoretical band dispersion along $k_\perp$, showing both the valence-band and 2DEG states, is shown in Fig.~\ref{Fig2}e; we note that out-of-plane confinement of the $\delta$-layer 2DEG is not included in this panel, so the 2DEG states inherit an apparent $k_\perp$ dispersion from the bulk tight-binding model rather than appearing as dispersionless subbands, and the $k_\perp$ width of the 2DEG features does not reflect the confinement in Fig.~\ref{Fig2}e. Confinement is, however, explicitly included in the theoretical calculations shown in Figs.~\ref{Fig2}a and~\ref{Fig2}c, where the $k_\perp$ width of the 2DEG states is governed by the envelope-function description of the confined states.

We find excellent agreement in the periodic appearance and suppression of spectral weight across successive Brillouin zones (also in Fig.~\ref{Fig2}a), especially the modulation of the valence-band intensity offset by one Brillouin zone along $k_\perp$ relative to the conduction-band (2DEG) states. The theoretical framework identifies the origin of both the zone-dependent extinction and its complementary character as the bonding and antibonding nature of the valence- and conduction-band states at the two band edges, acting through the two-atom basis of the silicon diamond structure, as we discuss fully below. This constitutes the first experimental observation and theoretical identification of such complementary zone-dependent extinction between band-edge states of distinct orbital symmetry.

Two further effects are evident in both the experimental data and the theoretical calculations, both most clearly visible in Fig.~\ref{Fig2}a. Within each Brillouin zone, the $-k_0$ 2DEG valley exhibits systematically weaker photoemission intensity than the $+k_0$ valley---an intra-zone asymmetry. There is also an overall gradual decay of 2DEG intensity with increasing $k_\perp$ across the full measurement range. Our theoretical model reproduces the intra-zone asymmetry and a gradual decay, although the calculated decay is steeper than the measured one. The intra-zone asymmetry traces its origin to the momentum-dependent relative phases of the atomic orbitals centered at the two silicon atoms in each unit cell. Time-reversal-symmetry related states at positive and negative momentum within the zone have opposite relative phases between these orbitals; as the photoemission intensity depends on the eigenstate's overlap with a finite-momentum final state, these relative phases are added to or subtracted from the final-state wave's relative phase, producing different magnitude photoemission matrix elements. We elaborate on this mechanism in the Discussion. The calculated decay reflects the atomic form factor, i.e.\ the Fourier-space envelope imposed by the finite spatial extent of the atomic orbitals, which we discuss in full in the Discussion section below.

\begin{figure}[t]
\centerline{\includegraphics[width=0.9\columnwidth]{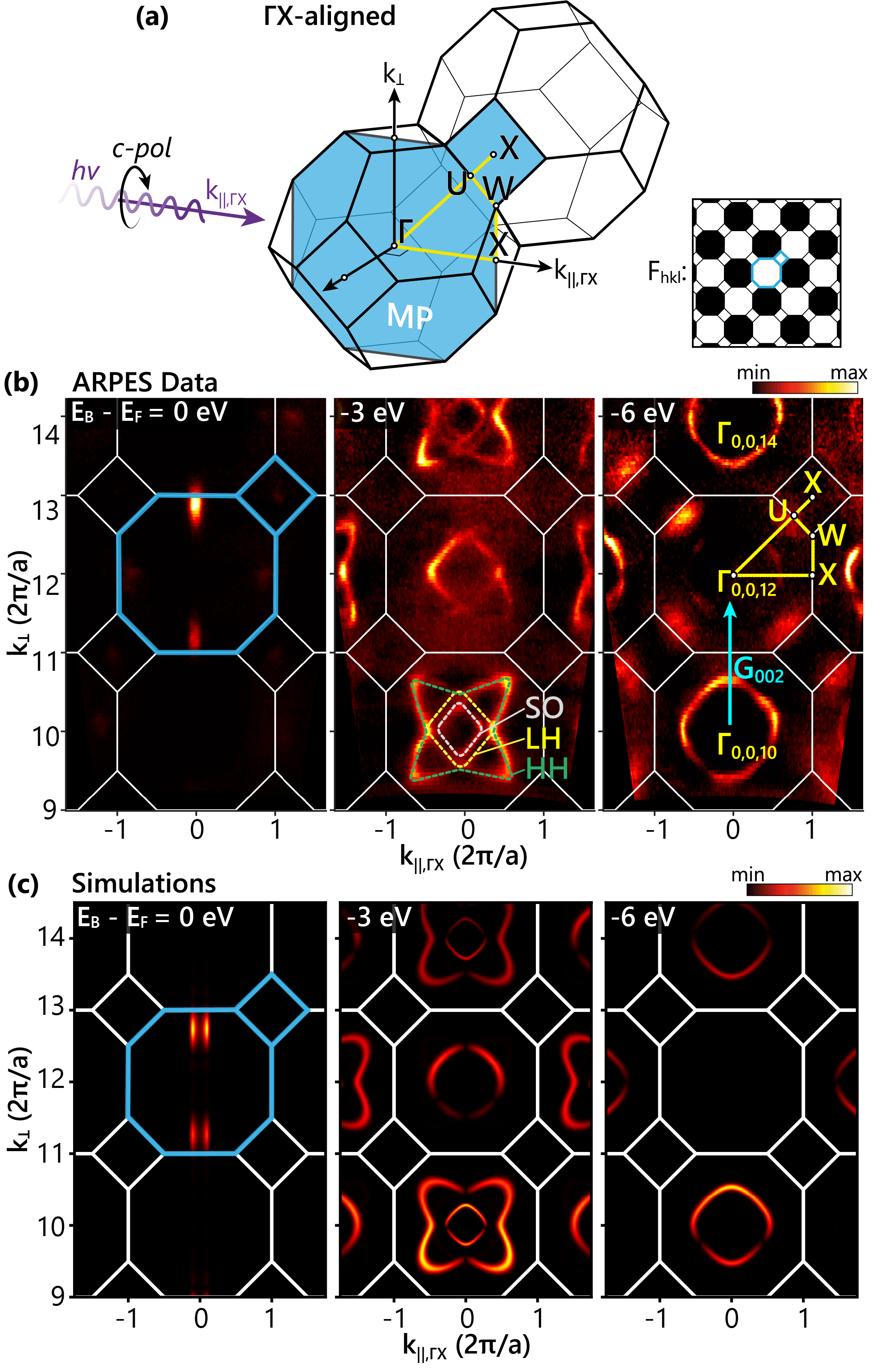}}
\caption{Iso-energetic maps in the $k_\perp$--$k_\parallel$ plane (here the $(\bar{\Gamma}\text{--}\bar{\mathrm{X}},\bar{\Gamma}\text{--}\bar{\mathrm{X}})$ plane). (a) Schematic of the measurement plane within the Brillouin zone; the inset ($F_{hkl}$) shows the expected checkerboard modulation of the photoemission structure factor, $|S_\mathrm{eff}|^2$, from interference between the two basis atoms (Eq.~\ref{eq:Seff_orbital}). (b) Experimental ARPES data and (c) theoretical simulations at three energies: $E_B - E_\mathrm{F} = 0$~eV (2DEG, Fermi level), $-3$~eV, and $-6$~eV (both VB). Zones that are bright for the 2DEG are weak for the VB, and vice versa, reflecting the complementary photoemission structure-factor modulation of conduction- and valence-band states. Blue outlines mark the zones highlighted in panel (a); dashed curves in the $-3$~eV panel of (b) indicate the HH, LH, and SO bands; the yellow path in the $-6$~eV panel marks the high-symmetry directions; $\mathbf{G}_{002}$ links $\Gamma_{0,0,10}$ and $\Gamma_{0,0,12}$.\label{Fig3}}
\end{figure}

\begin{figure}[t]
\centerline{\includegraphics[width=0.9\columnwidth]{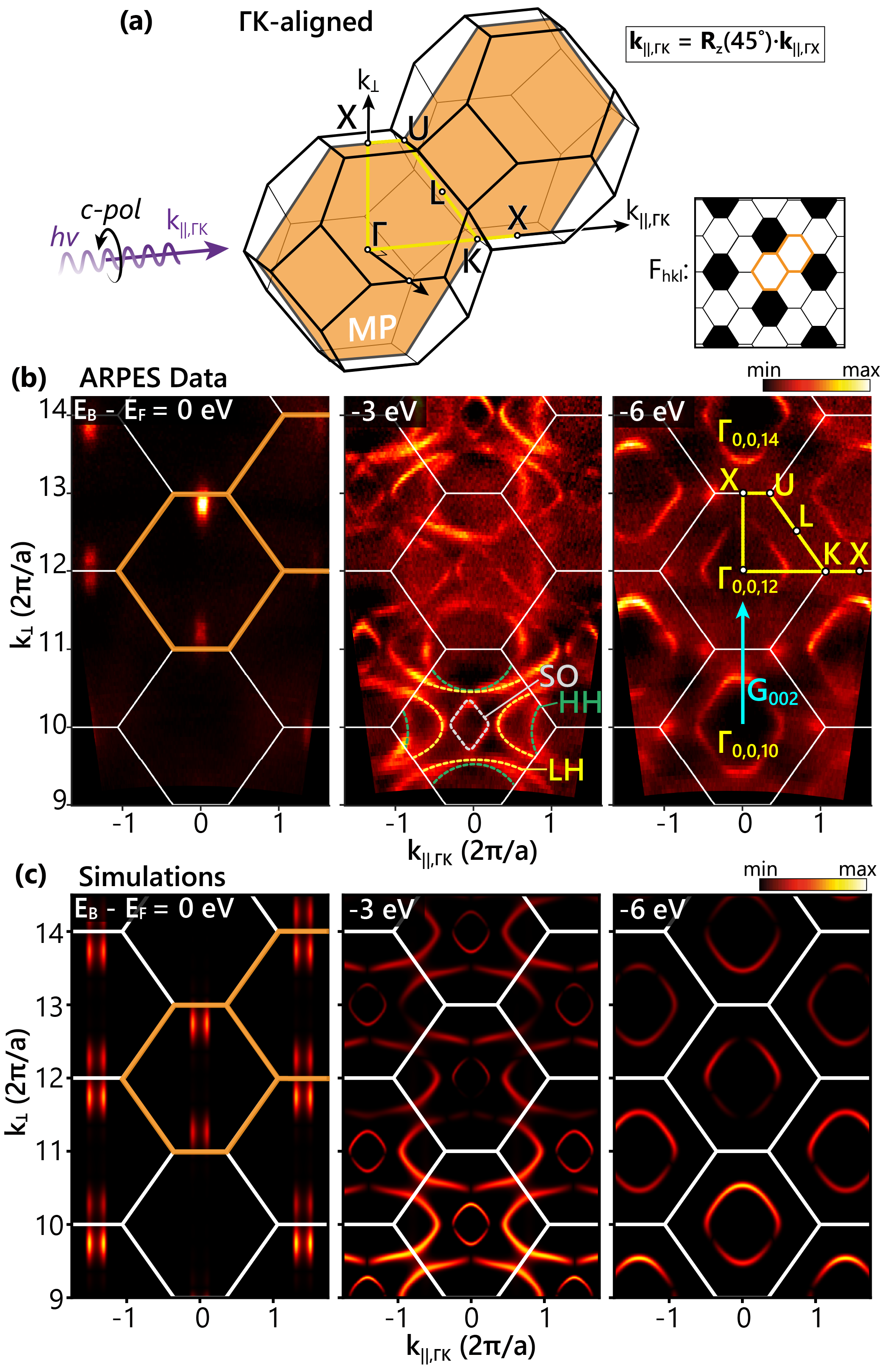}}
\caption{Iso-energetic maps in the $k_\perp$--$k_\parallel$ plane (here the $(\bar{\Gamma}\text{--}\bar{\mathrm{X}},\bar{\Gamma}\text{--}\bar{\mathrm{K}})$ plane), rotated $45^\circ$ azimuthally relative to Fig.~\ref{Fig3}. (a) Schematic of the measurement plane within the Brillouin zone; the inset ($F_{hkl}$) shows the expected modulation of the photoemission structure factor, $|S_\mathrm{eff}|^2$ (Eq.~\ref{eq:Seff_orbital}). (b) Experimental ARPES data and (c) theoretical simulations at three energies: $E_B - E_\mathrm{F} = 0$~eV (2DEG, Fermi level), $-3$~eV, and $-6$~eV (both VB). The zone-dependent intensity modulation is qualitatively similar to Fig.~\ref{Fig3} but with a more complex periodicity. At $-6$~eV, the simulations predict a VB intensity pattern complementary to the 2DEG; this inversion is less evident in the experimental data. Orange outlines mark the zones highlighted in panel (a); the dashed curves, high-symmetry path, and $\mathbf{G}_{002}$ are as in Fig.~\ref{Fig3}.\label{Fig4}}
\end{figure}

Figures~\ref{Fig3} and~\ref{Fig4} present iso-energetic maps over the $k_\parallel$--$k_\perp$ plane, extending the field of view along $k_\parallel$ to reveal the two-dimensional structure of the intensity modulations. Compared to the Fermi-surface map shown in Fig.~\ref{Fig2}b, these data enable a two-dimensional repeated-zone representation of the photoemission intensity. In addition to the Fermi surface that shows the 2DEG state, iso-energetic slices within the valence band at $-3$~eV and $-6$~eV are also shown. The two datasets differ by an effective $45^\circ$ azimuthal rotation: in Fig.~\ref{Fig3} the horizontal axis is aligned with the $\bar{\Gamma}\text{--}\bar{X}$ direction (corresponding to the $(100)$ crystallographic direction), whereas in Fig.~\ref{Fig4} it is aligned with the $\bar{\Gamma}\text{--}\bar{K}$ direction (corresponding to $(110)$). In both measurements, the momentum origin on the horizontal axis coincides with the $\Gamma$ point and the center zone in each panel is (0,0,12). Corresponding theoretical calculations are shown beneath each experimental dataset; in both geometries, the theoretical framework quantitatively accounts for the observed extinction patterns.

As anticipated by the modulations observed along $k_\perp$ in Fig.~\ref{Fig2}, the data in Figs.~\ref{Fig3} and~\ref{Fig4} show that the iso-energetic surfaces of both the conduction and valence bands exhibit pronounced intensity variations upon translation by reciprocal lattice vectors $\mathbf{G}_{hkl}$, such that these data extend the effect beyond $k_\perp$ to the full three-dimensional $k$-space. Figure~\ref{Fig3}b, which presents data in the $(\bar{\Gamma}\text{--}\bar{X},\bar{\Gamma}\text{--}\bar{X})$ plane, reveals a checkerboard-like modulation of the valence-band intensity (see inset of Fig.~\ref{Fig3}a). Specifically, the valence-band (the $-3$ and $-6$~eV panels of Fig.~\ref{Fig3}b) is suppressed in the central zone~$(0,0,12)$, while the nearest-neighbor zones to the left and right, $(-2,0,12)$, $(+2,0,12)$, and to its top and bottom, $(0,0,14)$ and $(0,0,10)$, exhibit high valence-band intensity. In contrast, the 2DEG (0~eV panel of Fig.~\ref{Fig3}b) is observed in zone $(0,0,12)$ in the center of the image, where the valence-band intensity is suppressed, but is absent in the zones above and below, $(0,0,14)$ and~$(0,0,10)$. The limited field of view does not allow us to determine the presence or absence of the 2DEG in the adjacent zones to the left and right, $(\pm2,0,12)$. The theoretical framework quantitatively accounts for this checkerboard modulation of both the valence bands and 2DEG subbands, as shown in Fig.~\ref{Fig3}c, and a larger field-of-view calculation that more clearly shows the checkerboard pattern is included in Supplemental Material Fig.~S1~\cite{SM}. The checkerboard pattern results from a two-atom-basis extinction effect, while the zone dependent differences of the 2DEG state and the valence bands are due to the distinct orbital character of the band edges, and we will elaborate on both effects in the Discussion.

A key question left open by Figs.~\ref{Fig2} and~\ref{Fig3} is whether the 2DEG and valence-band patterns differ by a global inversion or by a shift by a reciprocal lattice vector $\mathbf{G}_{hkl}$: in the $(\bar{\Gamma}\text{--}\bar{X},\bar{\Gamma}\text{--}\bar{X})$ plane, the checkerboard symmetry renders these two possibilities identical.
The $(\bar{\Gamma}\text{--}\bar{X},\bar{\Gamma}\text{--}\bar{K})$ data in Fig.~\ref{Fig4} exhibit a more complex modulation pattern than the simple checkerboard; because of this richer structure, they resolve the question and confirm that the 2DEG and valence-band patterns are related by a shift of one Brillouin zone along $k_\perp$, as we elaborate in the Discussion. The azimuthal rotation also brings a practical advantage: the intensity decay along $k_\perp$ and the intra-zone asymmetry between the $+k_0$ and $-k_0$ valleys are more clearly resolved in this geometry than in Fig.~\ref{Fig3}, illustrating that the choice of measurement plane significantly affects the visibility of these effects. These measurements establish that the complementary extinction between band-edge states of distinct orbital symmetry spans the full three-dimensional momentum space.

\section{Discussion}\label{sec:discussion}

We address first the periodic zone-to-zone modulation governed by the crystal structure factor, then the band-dependent extinction and its variation across $k$-space, and finally the more subtle intra-zone and atomic form factor effects visible in Fig.~\ref{Fig2}.

The periodic modulation of the photoemission intensity between adjacent Brillouin
zones under translation by reciprocal lattice vectors \(\mathbf{G}_{hkl}\) arises
from interference between the two silicon basis atoms. In the full expressions
(Eqs.~\ref{PI_bulk} and \ref{PI_delta}), the basis phase factor is weighted by
band- and orbital-dependent sublattice amplitudes
\(A_\alpha=\sum_\mu a_{\alpha\mu}\,\tilde{\phi}_{\alpha\mu}(\mathbf{q})\),
where $a_{\alpha\mu}$ are the LCAO coefficients of the initial state for orbital $\mu$ on sublattice $\alpha$. Applying momentum conservation to select the zone-labeling vector $\mathbf{G}_{hkl}$ and setting aside the smoothly varying polarization prefactor, the photoemission intensity reduces to $I \propto |S_\mathrm{eff}(\mathbf{G})|^2$, where the effective structure factor is
\begin{equation}
S_{\mathrm{eff}}(\mathbf{G})=\sum_\alpha A_\alpha\,e^{i\mathbf{G}\cdot\boldsymbol{\tau}_\alpha}
= A_1 + A_2\,e^{i\mathbf{G}\cdot\boldsymbol{\tau}_2}.
\label{eq:Seff_orbital}
\end{equation}
Here $\boldsymbol{\tau}_1=(0,0,0)$ and $\boldsymbol{\tau}_2=\tfrac{a}{4}(1,1,1)$
locate the two silicon basis atoms; with atom 1 placed at the origin, $e^{i\mathbf{G}\cdot\boldsymbol{\tau}_1}=1$ and $A_1$ carries no explicit phase factor. Different bands can exhibit different relative
phases and orbital mixtures on the two sublattices; to a first approximation, the physical content is
carried by the sign of $A_2$ relative to $A_1$, which encodes the orbital symmetry of the band on the two sublattice sites.

Since the two basis atoms are identical, $|A_1| \approx |A_2| = A$, and
reproducing the valence-band extinction pattern requires $A_1 \approx -A_2$:
the periodic part of the valence-band Bloch function must be antisymmetric
under interchange of the two sublattice sites. In the language of
tight-binding, this antisymmetry corresponds to the p-like orbital character
of the band edge: p-orbitals on the two atoms point toward each other along
the bond, so the same orbital orientation carries opposite sign on the two
sites.
Equation~\ref{eq:Seff_orbital} then reduces to $A(1-\exp(i\pi(h+k+l)/2))$.
The overall factor $A$ cancels in zone-to-zone comparisons; the interference
factor cycles with period four in $(h+k+l)$ and leads to complete extinction of
the valence-band photoemission intensity whenever
\begin{equation}
h+k+l=4n, \quad n \in \mathbf{Z}.
\label{eq:extinction}
\end{equation}
This condition naturally produces the checkerboard pattern of valence-band intensity
observed in Fig.~\ref{Fig3}, since in the $(\bar{\Gamma}\text{--}\bar{X},
\bar{\Gamma}\text{--}\bar{\mathrm{X}})$ plane translation between neighboring
Brillouin zones changes either $h$ or $l$ by 2, and hence $h+k+l$ by $\pm2$.
Equation~\ref{eq:extinction} also governs the valence-band intensity pattern in
Fig.~\ref{Fig4}: in the
$(\bar{\Gamma}\text{--}\bar{X},\bar{\Gamma}\text{--}\bar{\mathrm{K}})$ plane,
translations between neighboring interleaved hexagonal Brillouin zones correspond
to increments of $|h|=|k|=|l|=1$ along the diagonals and to $h=0$, $k=0$,
$|l|=2$ for vertical translations, naturally producing the valence-band modulation
pattern shown in the inset of Fig.~\ref{Fig4}a.

The conduction band instead requires the reversed relationship
$A_1 \approx A_2$: the periodic part of the Bloch function must be symmetric
under interchange of the two sublattice sites. In the language of
tight-binding, this symmetric combination is the antibonding counterpart of
the valence-band p-orbital combination, with the relative sign simply
reversed.
Equation~\ref{eq:Seff_orbital} then gives
$S_\text{eff}(\mathbf{G}) \propto (1 + \exp(i\pi(h+k+l)/2))$,
which vanishes instead when
\begin{equation}
h+k+l=4n+2, \quad n \in \mathbf{Z}.
\label{eq:extinction_CB}
\end{equation}
This complementary condition describes the 2DEG extinction observed in both
measurement geometries (Figs.~\ref{Fig3} and~\ref{Fig4}). The two extinction
conditions (Eqs.~\ref{eq:extinction} and~\ref{eq:extinction_CB}) differ by
$\Delta(h+k+l)=2$; since translating by one Brillouin zone along $k_\perp$ in
the (001) geometry changes $l$ by exactly 2, this corresponds to precisely one
zone step in $k_\perp$, accounting for the complementary patterns observed in
Figs.~\ref{Fig2}--\ref{Fig4}.

Close inspection of both the experimental and theoretical data further reveals that the cancellation in certain Brillouin zones is not perfect, with a faint residual signal remaining. In the experiment, we attribute this residual intensity to inevitable disorder in the silicon substrate, which relaxes strict momentum conservation and permits weak transitions that would otherwise be suppressed in a perfectly periodic crystal. A similar residual signal appears in the theoretical calculations; in this case it arises from deviations from phase differences of precisely $0$ and $\pi$, as expected for finite-momentum states within the silicon Brillouin zone.


The intra-zone asymmetry operates through a related, but more complex mechanism than zone extinction. The zone-extinction structure factor is perfect at only one momentum within the zone ({\it i.e.} typically zone center). The relative phase of the orbital contributions from the two silicon atoms will gain a momentum-dependent component otherwise. These phases, for the  $+k_0$ and $-k_0$ valleys, will be opposite, but in general not $0$ or $\pi$. As the final-state wave has definite momentum the total relative phase between the orbital contributions will not be the same (within a sign) for the $+k_0$ and $-k_0$ valleys, thus the photoemission intensity for these will differ. These features are visible not only from the emission of the 2DEG but also from the valence state intensities in
Figs.~\ref{Fig3}--\ref{Fig4}.

We note that this momentum-dependent orbital phase is a basic geometric property of the band-edge Bloch states. Polarization-dependent ARPES has recently been used to reconstruct the full quantum metric tensor of Bloch states in black phosphorus by extracting an analogous sublattice phase from the linear- and circular-dichroism dependence of the photoemission intensity on incident light polarization~\cite{Kim2025}. Our polarization-dependence measurements (Supplemental Material~\cite{SM}) demonstrate that silicon band-edge photoemission is similarly sensitive to this sublattice phase; extending these measurements to a fuller set of linear and circular polarizations resolved across the Brillouin zone would enable determination of the quantum metric tensor of silicon's valence- and conduction-band-edge states.

The decay of the 2DEG intensity with increasing $k_\perp$ is not explained by the increase in the inelastic mean free path (IMFP) with photon energy: for a $\delta$-layer buried 2~nm below the surface, a longer IMFP can only reduce the attenuation of the 2DEG signal by the overlying silicon, so it would not be expected to decrease the raw intensity. Such intensity decay with increasing photon energy can instead be influenced by the decrease of the photoionization cross-section, including core-orthogonalization contributions to the photoemission matrix element. However, neither IMFP nor core-orthogonalization effects are included in our theoretical model, yet it still shows a decaying intensity. In our tight-binding calculation, this decaying intensity arises from the atomic form factor --- i.e.\ the exponential radial decay of the atomic orbitals --- and can be understood by inspecting the photoemission matrix elements. That is, the Fourier transform of a Bloch state factorizes into a lattice sum encoding a selection rule that is dependent on the reciprocal lattice, and the Fourier transform of the constituent atomic orbital. The latter is centered around $\mathbf{q}=0$ and as a result it imposes a smooth decaying envelope on the photoemission intensity. With both curves scaled to unity at the lowest-energy peak, the calculated decay is steeper than the measured decay (Fig.~\ref{Fig2}a). The sign of this difference is consistent with the omitted IMFP: the attenuation of the buried 2DEG signal by the overlying silicon decreases with photon energy, which flattens the measured decay. The omitted decrease of the photoionization cross-section acts in the opposite direction. The calculated decay also depends on the radial extent of the tight-binding atomic orbitals; the hydrogenic orbitals used here are more diffuse than the true orbitals, which steepens the decay. The smooth valence part of the wavefunction (as opposed to the core-orthogonalized part) in our tight-binding model, through the atomic form factor, therefore accounts for the existence of the decay, but not necessarily its rate. More realistic orbitals (multi-$\zeta$ Hartree--Fock, numerical atomic orbitals from density-functional calculations, or maximally localized Wannier functions), combined with a more complete tight-binding parametrization such as $sp^3d^5$, would allow a quantitative comparison of the decay along $k_\perp$. Disentangling the relative contributions of the smooth and core-orthogonalized components would require all-electron calculations (e.g., augmented- or orthogonalized-plane-wave methods~\cite{SinghNordstrom2006}) of the radial photoemission matrix elements, while isolating the IMFP contribution would require a model that explicitly includes the electron IMFP, such as a one-step photoemission calculation incorporating the energy-dependent electron self-energy~\cite{Braun2013}; both are beyond the scope of the present work.

We note that, since the intensity decay along $k_\perp$ is linked, at least in part, to the atomic form factor and the intra-zone asymmetry encodes a relative orbital phase, both carry information about the spatial form and symmetry of the atomic wavefunctions. Reconstructing orbital shapes from photoemission data has been demonstrated for molecules through molecular orbital tomography, where the continuous momentum-space intensity distribution is Fourier-inverted to recover the real-space orbital density~\cite{Puschnig2009}. In a crystal, translational symmetry restricts the sampling of the atomic form factor to a discrete set of reciprocal lattice vectors, rather than the continuous map available for molecules; nevertheless, our results suggest that measurements spanning a sufficient range of Brillouin zones could offer an analogous route to reconstructing atomic orbital shapes and symmetry in a crystalline bonding environment. This same orbital information is precisely the microscopic input required by orbitronics, the study of orbital angular momentum transport, and experimentally constraining these parameters via ARPES could help refine predictions of the intrinsic orbital Hall effect in silicon's degenerate $p$-like valence band~\cite{Bernevig2005}.

From a practical perspective, our results show that investigations of the
silicon conduction band in $k_\perp$ by ARPES benefit from aligning the measurement plane
along (\(\bar{\Gamma}\text{--}\bar{\mathrm{K}},\bar{\Gamma}\text{--}\bar{\mathrm{X}}\))
and centering the measurement on a Brillouin zone with
\(|h|=|k|=1\). In this geometry, the photoemission structure factor lifts all
symmetry-imposed selection rules along \(k_\perp\), allowing conduction-band
states to be observed in every Brillouin zone (Fig.~\ref{Fig4}b,c). This configuration therefore provides an optimal geometry for probing the silicon conduction band by
photoemission. More generally, because this strategy follows directly from an analysis of the photoemission structure factor, it can be
straightforwardly extended to identify optimal measurement geometries in other
material systems.

Often it will nevertheless be necessary to measure in the more typical $(\bar{\Gamma}\text{--}\bar{X},\bar{\Gamma}\text{--}\bar{X})$ plane centered on normal emission, e.g., in order to investigate simultaneously subbands originating from the in- and out-of-plane valleys. In this case, our results can be extrapolated to predict photon-energy windows---both higher and lower---in which the silicon conduction band yields non-zero
photoemission matrix elements. Applying this analysis to lower photon energies
indicates that the conduction band will be observable for photon energies in
the range 36--113~eV, consistent with previous ultraviolet ARPES studies
\cite{Miwa2014,Miwa2013,Mazzola2018,Strocov2010}. Beyond this, the same framework
provides a practical guide for optimizing experimental parameters for future
hard X-ray (HX) ARPES measurements aimed at probing buried silicon
nanostructures located up to \(\sim\)10~nm beneath the surface.

As a final comment, we note that related zone-dependent intensity variations in silicon have been reported using electron momentum spectroscopy~\cite{Vos2006}, a charged-particle scattering technique, reflecting the symmetry of the Bloch wavefunctions imposed by the two-atom basis of silicon. Our SX-ARPES measurements reveal a broader manifestation that includes this symmetry in the form of a photoemission structure factor governed by orbital interference, affecting both valence- and conduction-band states.

\section{Conclusion}\label{sec:conclusion}

We have investigated the photoemission intensity of valence- and
conduction-band states in silicon 2DEGs associated with \(\delta\)-layer systems over an extended
region of momentum space and demonstrated a pronounced, systematic modulation
between equivalent Brillouin zones. This constitutes the first experimental observation and theoretical identification of complementary zone-dependent extinction between band-edge states of distinct orbital symmetry, extending across the full three-dimensional momentum space.
A compact theoretical framework combining tight-binding and envelope-function methods establishes that this behavior arises from photoemission structure-factor effects associated with the two-atom basis of the diamond crystal structure adopted by silicon, further shaped by band- and orbital-dependent matrix elements, leading naturally to complementary bright and dark zones for valence- and conduction-band states. In addition, we find that the decay of photoemission intensity across Brillouin zones is linked, at least in part, to the atomic form factor, and that intra-zone intensity modulations arise from orbital phases and their interference with the final-state electron wave phase between the two silicon atom positions. This establishes that \emph{a priori}
consideration of the photoemission structure factor is essential for predicting
where conduction-band states can be accessed in ARPES experiments, and provides
a foundation for reading orbital-symmetry and phase information from photoemission intensities in silicon, a framework for interpreting the photoemission intensities of $\delta$-layer states, and direct guidance for characterizing deeply buried $\delta$-layers by future hard X-ray ARPES, while also pointing toward routes for extracting orbital-transport (orbitronics) parameters and the quantum metric tensor of silicon's band-edge states from future polarization-resolved measurements.

\begin{acknowledgments}
We acknowledge helpful discussions with Anna Sophia Hartl and the beamtime support provided by Alla Chikina and Niels B. M. Schr\"{o}ter and the excellent technical support from Leonard Nue. The project was financially supported by the Engineering and Physical Sciences Research Council (EPSRC) project EP/M009564/1, the EPSRC Centre for Doctoral Training in Advanced Characterization of Materials (EP/L015277/1), the Paul Scherrer Institute (PSI) and the European Union Horizon 2020 Research and Innovation Program, within the Hidden, Entangled and Resonating Order (HERO) project (810451). Procopios Constantinou was partially supported by Microsoft Corporation. Theoretical simulations of the photoemission spectroscopy were supported by the US Air Force Office of Scientific Research under Award No. FA9550-24-1-0355.
\end{acknowledgments}

\subsection*{Author Contributions}

The project was conceived by G.~Aeppli, N.J.~Curson and S.R.~Schofield. Samples were fabricated by P.~Constantinou and T.J.Z.~Stock. SX-ARPES measurements were performed by P.~Constantinou, T.J.Z.~Stock, V.N.~Strocov, and S.R.~Schofield. The theoretical framework was developed by N.R.S.~van Venrooij and M.E.~Flatté, who carried out the analytical and computational work. Analysis and interpretation of the results were carried out by N.R.S.~van Venrooij, P.~Constantinou, V.N.~Strocov, G.~Aeppli, M.E.~Flatté, and S.R.~Schofield. The manuscript was written by N.R.S.~van Venrooij, P.~Constantinou, M.E.~Flatté, and S.R.~Schofield, with input from all authors.

\subsection*{Data Availability Statement}

The experimental data that support the findings of this article are publicly available~\cite{ZenodoData}. The tight-binding photoemission code used for the simulations is publicly available~\cite{ZenodoCode}.

\subsection*{Conflicts of Interest}

The authors declare no conflict of interest.

\subsection*{AI Use Disclosure}

Claude Sonnet 5.5 (Anthropic) was used to assist in developing and debugging the photoemission simulation code. It was also used to check the analytical derivations in the main text and Supplemental Material, which were carried out by the authors. The authors directed this work, reviewed all AI-generated code, tested it where possible against standard results such as the silicon band structure, and assessed each of Claude's comments on the derivations before acting on it. The authors take full responsibility for the content.

\bibliography{references}

\clearpage
\onecolumngrid
\pdfximage{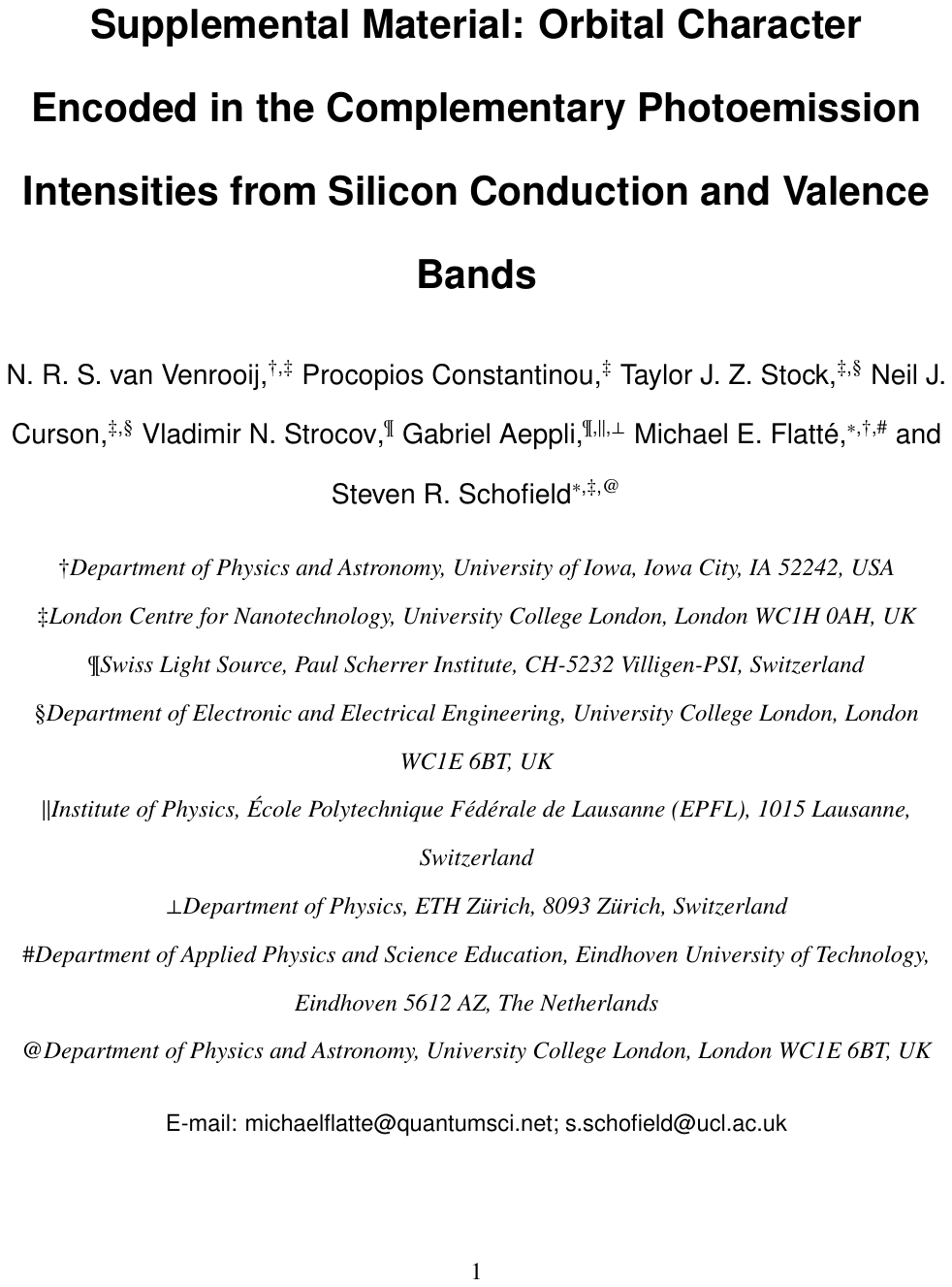}
\edef\suppnpages{\the\pdflastximagepages}
\newcount\supppage
\supppage=0
\loop
  \advance\supppage by 1
  \clearpage
  \thispagestyle{empty}
  \noindent\includegraphics[page=\the\supppage,width=\textwidth,height=0.95\textheight,keepaspectratio]{supporting_information.pdf}
\ifnum\supppage<\suppnpages
\repeat

\end{document}